\documentclass[prb,twocolumn,amssymb, nobibnotes, aps, superscriptaddress]{revtex4-2}
\usepackage{amsmath}
\usepackage{graphicx}
\usepackage{bm}
\usepackage{graphicx}
\usepackage{float}
\usepackage{subfigure}
\usepackage{makecell}
\usepackage{booktabs}
\usepackage{natbib}
\usepackage{color}
\usepackage[colorlinks=true, allcolors=blue]{hyperref}
\usepackage{wasysym}
\usepackage[utf8]{inputenc}

\usepackage{appendix}
\usepackage{changes}

\begin{document}
\title{Self-similar quantum behavior in zigzag-edged graphene Sierpinski gaskets}%

\author{Xiaotian Yang}
\email[These authors contributed equally to this work.]{}
\affiliation{Key Laboratory of Low-Dimensional Quantum Structures and Quantum Control of Ministry of Education, Key Laboratory for Matter Microstructure and Function of Hunan Province, School of Physics and Electronics, Hunan Normal University, Changsha 410081, China}

\author{Qi Yao}
\email[These authors contributed equally to this work.]{}
\affiliation{Quantum Science Center of Guangdong-Hong Kong-Macao Greater Bay Area (Guangdong), Shenzhen 518045, China}

\author{Weiqing Zhou}
\affiliation{Key Laboratory of Artificial Micro- and Nano-structures of Ministry of Education and School of Physics, Wuhan University, Wuhan 430072, China}
\affiliation{Quantum Computation Division, Wuhan Institute of Quantum Technology, Wuhan, 430206, China}

\author{Yunhai Li}
\affiliation{Quantum Computation Division, Wuhan Institute of Quantum Technology, Wuhan, 430206, China}
\affiliation{Key Laboratory of Artificial Micro- and Nano-structures of Ministry of Education and School of Physics, Wuhan University, Wuhan 430072, China}

\author{Wei Li}
\affiliation{School of Materials and Environmental Engineering, Chengdu Technological University, Zhongxin Road, Chengdu, 610031, China}

\author{Shengjun Yuan}%
\email[Corresponding author: ]{s.yuan@whu.edu.cn}
\affiliation{Key Laboratory of Artificial Micro- and Nano-structures of Ministry of Education and School of Physics, Wuhan University, Wuhan 430072, China}
\affiliation{Quantum Computation Division, Wuhan Institute of Quantum Technology, Wuhan, 430206, China}
\affiliation{School of Artificial Intelligence, Wuhan University, Wuhan, 430072, China}


\begin{abstract}
In this work, we construct graphene Sierpinski gasket (G-SG) fractals with zigzag-edged pores using a bottom-up self-similar iteration scheme. Within a tight-binding framework, we investigate the electronic structure, quantum transport, and plasmonic response of the quantum electron gas in G-SG. Our results show that both the density of states and the real-space distribution of quasi-eigenstates exhibit clear self-similar features across different iteration orders. The quantum conductance displays a central insulating gap and strong conductance fluctuations outside the gap region. Applying box-counting analysis to these fluctuations, we find that the box-counting dimension ($d_{\rm BC}$) of G-SG converges to approximately $1.66$. Compared with the value of $1.22$ reported for a conventional triangular-lattice
Sierpinski gasket, the $d_{\rm BC}$ obtained for G-SG is much closer to the Hausdorff dimension ($d_{\mathrm{H}}=1.58$). This suggests that the $d_{\mathrm{BC}}$ can still serve as a meaningful and experimentally accessible indicator of the underlying fractal geometry. Furthermore, G-SG supports strongly localized plasmon modes whose spatial profiles differ from those of the more extended modes reported for a square-lattice Sierpinski carpet. These results clarify how the self-similar geometry of G-SG is reflected in its electronic, transport, and plasmonic properties, providing guidance on the design of graphene-based fractal devices for electronic and optical modulation.
\end{abstract}
\maketitle

\section{INTRODUCTION}\label{sec:Introduction}
Fractal geometries have attracted increasing interest in condensed matter physics and materials science. Their self-similarity, aperiodicity, and non-integer dimensionality make them suitable for exploring electronic phenomena beyond conventional integer-dimensional systems \cite{mandelbrot1982fractal,gefen1984phase,geometryoffractal,pietronero2012fractals,feder2013fractals}. In recent years, advances in experimental synthesis, nanofabrication, and artificial lattice engineering have made it possible to realize a variety of fractal structures across different physical platforms. The Sierpinski gasket (SG) and the Sierpinski carpet (SC) are two representative examples of such structures. Bottom-up approaches, including molecular self-assembly \cite{jiang2017constructing,zhang2016robust,zhang2015controlling,sun2015surface,tait2015self,shang2015assembling,newkome2006nanoassembly} and template-guided packing \cite{li2017packing} have been used to fabricate SG-type flakes and nanoribbon structures. In parallel, electronic quantum fractals have been engineered by atomic manipulation using scanning tunnelling microscopy \cite{kempkes2019design,PhysRevLett.126.176102}, while photonic fractal lattices have been realized in optical waveguide arrays fabricated by femtosecond-laser writing \cite{xu2021shining}. Besides, an acoustic fractal lattice was constructed from coupled resonators, and its local acoustic response was measured \cite{li2022higher}.
These experimental developments have stimulated extensive theoretical investigations of fractal systems, including their electronic spectra\cite{salvati2026emergence,lage2026orbital,yao2024wave,yao2023energy,pedersen2020graphene,kosior2017localization}, quantum transport \cite{rodriguez2025fractal,sandoval2025transport,2016transport,iliasov2020hall,fremling2020existence,PhysRevB.94.161115},
plasmon confinement \cite{westerhout2018plasmon}, flat bands \cite{lage2022electronic,nandy2021controlled,pal2018flat}, topological phases \cite{eek2025fractality,song2026fractal,canyellas2024topological,lage2025topological,osseweijer2024haldane,manna2023inner,manna2022higher,ivaki2022topological,sarangi2021effect,yang2020photonic,pai2019topological,brzezinska2018topology}, superconductivity \cite{manna2024noncrystalline,iliasov2023strong}, Josephson effects \cite{amundsen2024josephson}, magnetic-flux-induced modes \cite{bhattacharya2025localization,pal2025fractal}, and entanglement entropy and contour in the scaling limit \cite{zhou2024entanglement}.

Graphene offers a particularly promising platform for realizing fractal electronic systems on a honeycomb lattice. Its electronic structure can be tuned locally, allowing fractal patterns to be introduced through external fields \cite{fang2017enhanced,de2020graphene,wang2024dispersion,huber2020gate,santos2013electric,yang2020confined}, vacancy engineering \cite{yang2024electronic,geng2013fractal,bouzerar2020quantum,mao2016realization}, and chemical functionalization \cite{yang2022electronic,georgakilas2012functionalization,feng2016two,ferrari2015science}. Compared with square-lattice systems, graphene has been shown to support effective fractional-dimensional electronic behavior under relatively weak external electric fields \cite{yang2020confined}. In graphene SC systems, the fractal geometry leaves pronounced signatures in quantum conductance fluctuations. The box-counting dimension of these fluctuations remains in good agreement with the Hausdorff dimension in both AA- and AB-stacked bilayer graphene SCs, even in the presence of interlayer coupling \cite{yang2024electronic}. Moreover, chemical functionalization provides an additional route for spatially separating electron- and hole-dominated states in graphene fractals \cite{yang2022electronic}. These studies show that graphene can host well-defined fractal structures with tunable electronic properties. In graphene SCs, the scaling of conductance fluctuations offers a way to probe the underlying fractal geometry. This finding provides a basis for examining whether a similar connection between geometry and quantum transport holds in other fractal structures.

\begin{figure*}[tbp]
\centering
\includegraphics[width=16cm]{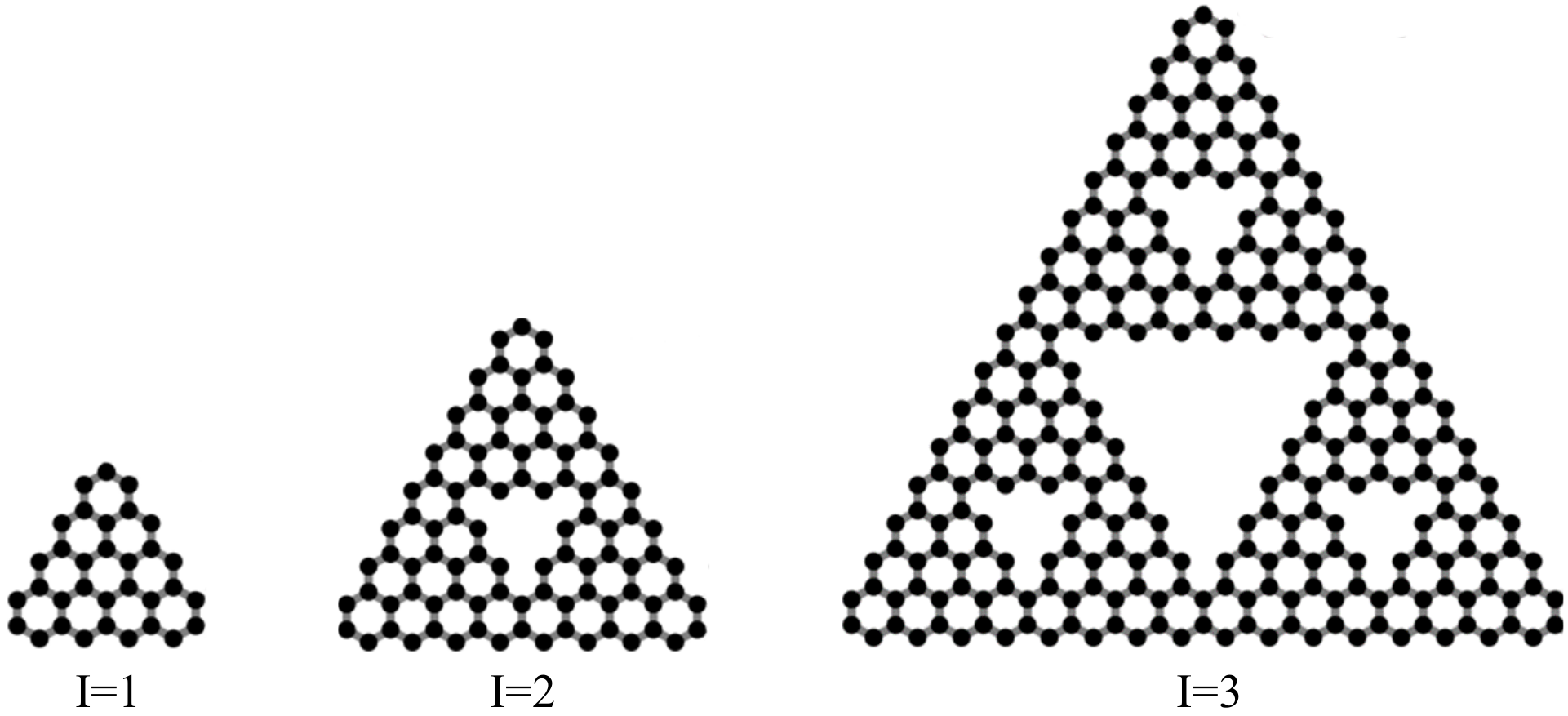}
    \caption{Schematic diagram of graphene Sierpinski gasket (G-SG) fractals with zigzag-edged pores via a bottom-up self-similar iteration method. When G-SG changes from the $I$th iteration to the ($I$+1)th iteration, the unit is replicated with ${\cal N}=3$ times larger in area and ${\cal L}=2$ times larger in width. The sample width $W = 4 \times 2^{I-1} a= 2^{I+1} a$  with $a=2.46$ ${\rm \AA}$ as the lattice constant of graphene. }
    \label{sample}
\end{figure*}

Previous studies, including our recent work, have clarified several key aspects of electronic behavior and control strategies in graphene Sierpinski carpet fractals \cite{yang2020confined,yang2022electronic,yang2024electronic}. Sierpinski-gasket fractals have also received attention in a number of theoretical models and artificial-lattice platforms. Nevertheless, for graphene-based Sierpinski gasket systems, a systematic understanding of their electronic and transport properties is still incomplete. In particular, the connection between quantum transport signatures and the underlying fractal geometry has not yet been examined in sufficient detail. This issue is important because SG and SC fractals differ substantially in connectivity, boundary configuration, and scaling structure, which may lead to distinct electronic spectra, conductance fluctuations, and localization behavior. Moreover, when a SG geometry is implemented on a graphene honeycomb lattice, the resulting zigzag-edged pores are expected to introduce abundant edge-localized states, further enriching the interplay between fractal topology and electronic response. Therefore, a detailed investigation of zigzag-edged graphene Sierpinski gasket (G-SG) fractals is necessary to clarify how their self-similar geometry manifests in electronic, transport, and plasmon modes.

In this work, we construct graphene Sierpinski gasket fractals with zigzag-edged pores through a bottom-up iteration. We used a tight-binding framework to study their electronic structure, quantum transport, and plasmonic response. The density of states and selected quasi-eigenstate distributions exhibit self-similar features across iterations. Zigzag edge states give rise to the zero-energy peak, and the spectral gaps on either side coincide with conductance gaps. The box-counting dimension of the conductance fluctuations approaches 1.66 at high iteration orders, closer to the Hausdorff dimension than the value reported for a conventional triangular-lattice gasket \cite{2016transport}. We also find that selected plasmon modes are strongly confined in real space.

The remainder of this paper is organized as follows. In Sec.~\ref{sec:Model}, we describe the tight-binding model and details of applied numerical methods. In Sec.~\ref{sec:Results}, we present the electronic structure, quasi-eigenstate distributions, quantum conductance, box-counting analysis, and plasmonic response of G-SG fractals. Finally, Sec.~\ref{sec:Summary} summarizes the main conclusions.

\section{MODEL AND METHODS}\label{sec:Model}
G-SG fractals are constructed using a bottom-up self-similar iteration scheme. For example in Fig.~\ref{sample}, a previous iteration structure is copied ${\cal N}=3$ times to make a next iteration that is ${\cal L}=2$ times larger in width. The G-SG's fractal dimension is defined by the Hausdorff dimension $d_{\rm H}  \equiv \log_{{\cal L}}{\cal N}$ $\simeq 1.58$. 
The behaviors of electrons and holes in these G-SG systems are governed by the following tight-binding Hamiltonian
\begin{equation}
\begin{aligned}
H = -\sum_{<i,j>}t_{ij}c^{\dag}_{i}c_{j}+\sum_{i}\varepsilon_{i}c^{\dag}_{i}c_{i},
\end{aligned}
\label{equation1}
\end{equation}
where $t_{ij}$ is electron hopping between two nearest-neighbor $i$-th and $j$-th sites and $\varepsilon_{i}$ denotes on-site potential of $i$-th site. $c_i^{\dag}$ and $c_j$ are creation and annihilation operators. Here, we take on-site potential to be zero and only consider nearest-neighbor hoppings.

We use the tight-binding propagation method (TBPM)~\cite{TBPM} to calculate the density of states (DOS) and quasi-eigenstates of large G-SG structures. The method propagates a state vector in real time through repeated multiplications by the sparse Hamiltonian $H$, avoiding explicit diagonalization and enabling simulations of systems with millions of sites. 
We start the evolution of a quantum system with a random initial state $|\varphi(0)\rangle$, which is normalized superposition of all basis states $\sum_{n}A_{n}|n\rangle$. The DOS is calculated via Fourier transform of the correlation function \cite{TBPM,hams2000fast}:
\begin{equation}
\begin{aligned}
D(E)=\frac{1}{2\pi}\int_{-\infty}^{\infty}e^{iEt}\langle\varphi(0)|e^{-iHt}|\varphi(0)\rangle dt.
\end{aligned}
\label{equation2}
\end{equation}
After the Fourier transform of states at different time during the evolution $|\varphi(t)\rangle = e^{-iHt}|\varphi(0)\rangle$, we obtain the quasi-eigenstates $|\psi(E)\rangle$ by \cite{TBPM,kosloff1983fourier}
\begin{equation}
\begin{aligned}
|\psi(E)\rangle&=\frac{1}{2\pi}\int_{-\infty}^{\infty}dte^{iEt}|\varphi(t)\rangle\\&=\frac{1}{2\pi}\sum_{n}A_{n}\int_{-\infty}^{\infty}dte^{i(E-E_{n})t}|n\rangle\\&=\sum_{n}A_{n}\delta(E-E_{n})|n\rangle,
\end{aligned}
\label{equation3}
\end{equation}
which can be further normalized as
\begin{equation}
\begin{aligned}
|\psi(E)\rangle=\frac{1}{\sqrt{\sum_{n}|A_{n}|^{2}\delta(E-E_{n})}}\sum_{n}A_{n}\delta(E-E_{n})|n\rangle.
\end{aligned}
\label{equation4}
\end{equation}


For the finite fractal structure, one can make an average by different realizations of random coefficients $A_{n}$ to obtain more accurate results of $D(E)$ and $|\psi(E)\rangle$. The numerical implementation of TBPM method is applied in TBPLaS \cite{li2026tbplas,li2023tbplas}, which is an open-source package \cite{TBPLaS} for building and solving tight-binding models, with emphasis on handling large systems.

To calculate the plasmonic response, we use the real-space random-phase approximation (RPA) following Westerhout \textit{et al.}~\cite{westerhout2018plasmon,Westerhout_plasmon,wang2015plasmonic} and the eigenstates of the finite, single-orbital tight-binding Hamiltonian in Eq.~\ref{equation1}. The dielectric operator maps the total potential to the external potential. In the site basis its matrix elements are
\begin{equation}
\label{eq:plasmon_dielectric}
\epsilon_{ij}(\omega)=\delta_{ij}-\sum_k (V_{\mathrm{C}})_{ik}\, \chi^0_{kj}(\omega),
\end{equation}
where $V_{\mathrm{C}}$ is the Coulomb matrix, with $(V_{\mathrm{C}})_{ij}=e^2/(4\pi\epsilon_0|\mathbf{r}_i-\mathbf{r}_j|)$ for $i\ne j$ and a finite on-site term. Here $\epsilon_0$ is the vacuum permittivity. The noninteracting polarizability is obtained from the tight-binding eigenstates as
\begin{equation}
\label{eq:plasmon_polarizability}
\chi^0_{ij}(\omega)=2\sum_{m,n}
\frac{(f_m-f_n)\psi_m^*(i)\psi_n(i)\psi_n^*(j)\psi_m(j)}
{\hbar\omega+E_m-E_n+\mathrm{i}\Gamma}.
\end{equation}
Here $\psi_m(i)=\langle\mathbf{r}_i|m\rangle$, $E_m$ is the energy of
$|m\rangle$, $\Gamma$ is the energy broadening, and the factor of two
accounts for spin degeneracy. The Fermi-Dirac occupations are
$f_m=[1+\exp((E_m-\mu)/(k_{\mathrm{B}}T))]^{-1}$ at chemical potential
$\mu$ and temperature $T$.

We obtain the real-space mode profiles by solving the right eigenvalue problem for the dielectric operator,
\begin{equation}
\label{eq:plasmon_eigenmode}
\hat{\epsilon}(\omega)|\phi_n(\omega)\rangle
=\epsilon_n(\omega)|\phi_n(\omega)\rangle.
\end{equation}
At a fixed frequency, the modal loss $-\operatorname{Im}[1/\epsilon_n(\omega)]$ ranks the eigenmodes.

To resolve the response at a given momentum transfer along $x$, we project the same dielectric operator onto a normalized plane wave $|q_x\rangle$. The negative imaginary part of the reciprocal of this scalar projection gives the momentum-resolved loss used for comparison with electron energy-loss spectroscopy (EELS)~\cite{westerhout2018plasmon},
\begin{equation}
\label{eq:plasmon_eels}
L(q_x,\omega)=-\operatorname{Im}\!\left[
\frac{1}{\langle q_x|\hat{\epsilon}(\omega)|q_x\rangle}
\right].
\end{equation}
The plane-wave component at site $i$ is
$\langle\mathbf{r}_i|q_x\rangle=N_{\mathrm{s}}^{-1/2}
\exp(\mathrm{i}q_xx_i)$, where $N_{\mathrm{s}}$ is the number of sites.

For the transport properties, we adopt the quantum transport simulator Kwant to do the numerical calculations \cite{kloss2021tkwant,groth2014kwant}. In Kwant, the system considered is treated as a scattering region. The scattering matrix $S_{ij}$ and the wave function inside the scattering region $\phi_{n}^{S}$ are the main raw output. They are calculated by matching the wave function in the lead to the wave function in the scattering region. After $S_{ij}$ is obtained, the quantum conductance $G_{ab}=dI_{a}/dV_{b}$ can be calculated by the Landauer formula
\begin{equation}
\begin{aligned}
G_{ab}=\frac{e^2}{h}\sum_{i\in{a},j\in{b}}|S_{ij}|^2,
\end{aligned}
\label{equation7}
\end{equation}
where $a$ and $b$ refer two electrodes.

\begin{figure*}[tbp]
\centering
\includegraphics[width=1.0\textwidth]{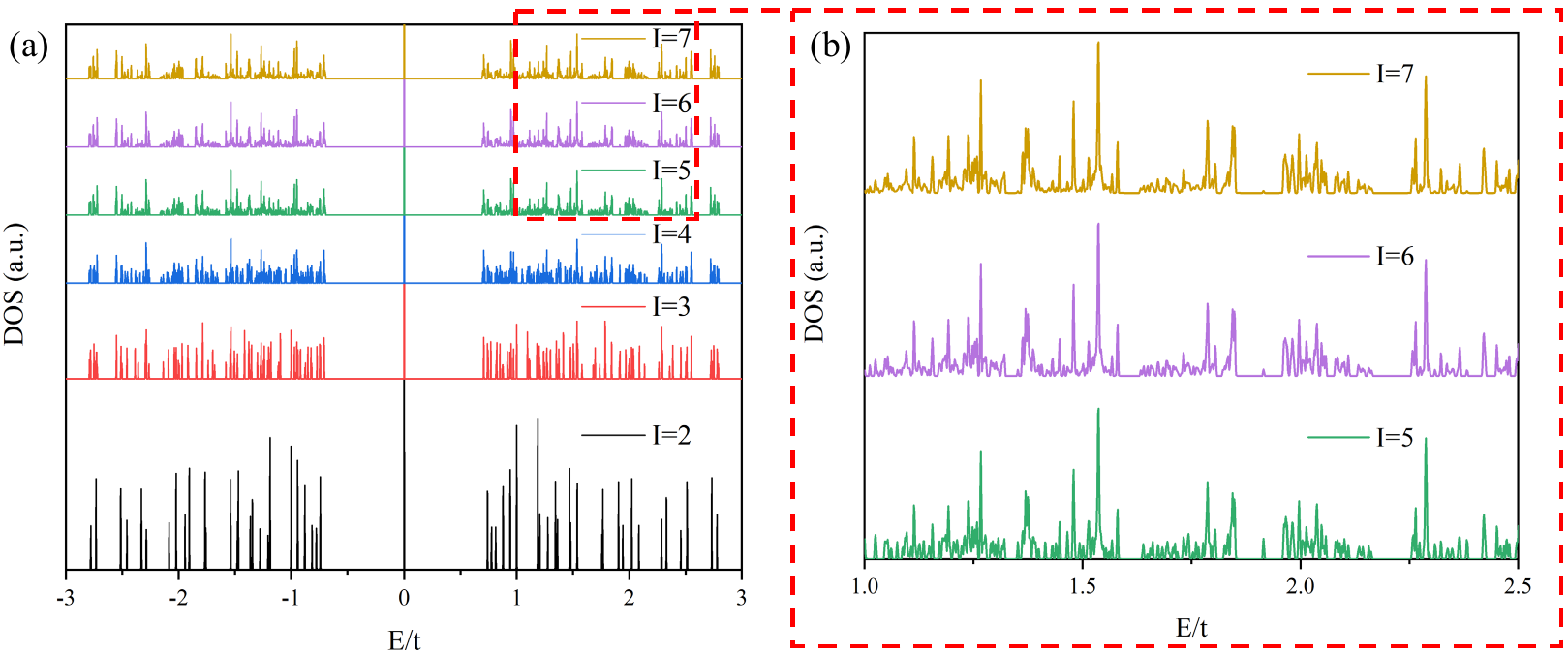}
\caption{(a) DOS as function of energy, calculated from $-3t$ to $3t$ for G-SG varying from 2 to 7 iterations. (b) The zoom figure shows the DOS results within a narrower energy range ($1.0<E/t<2.5$), with the iterations from 5 to 7.} 
\label{DOS}
\end{figure*}

\section{RESULTS AND DISCUSSION}\label{sec:Results}
\subsection{Density of states}
Fig.~\ref{DOS}(a) illustrates the density of states (DOS) of G-SG fractals for iteration $I=2$ to $7$ as a function of the normalized energy $E/t$. For low iteration orders, such as $I=2$ and $I=3$, the DOS consists of a series of separated delta-like peaks. This discrete spectral structure reflects the relatively small number of atomic sites, which limits the dimension of the tight-binding Hamiltonian and hence the number of single-particle eigenstates. As the iterative process proceeds, the atom count in G-SG grows exponentially, and the spacing between neighboring energy levels is reduced. Consequently, the discrete peaks become denser and gradually evolve into a quasi-continuous spectrum. 

A prominent feature of the DOS is the emergence of two symmetric gaps on both sides of the zero-energy peak, approximately in the ranges $-0.69<E/t<0$ and $0<E/t<0.69$. Within these energy windows, the DOS is strongly suppressed, indicating the absence of available electronic states in the corresponding intervals. This is in contrast to pristine graphene, which is gapless at the Dirac point. The gap opening can be attributed to the combined effects of fractal geometry and boundary confinement in the G-SG structure. The iterative removal of triangular regions and the resulting connectivity constraints modify the electronic spectrum and suppress state formation near the Fermi level except at $E/t=0$.

At $E/t=0$, the DOS exhibits a pronounced central peak. This peak originates from zigzag edge states associated with both the outer boundary of the sample and the internal pore edges generated during the fractal construction. Because each iteration introduces additional zigzag-edged pores, the number of edge-localized states increases substantially, leading to a strong accumulation of spectral weight at zero energy. This zero-energy peak provides a characteristic electronic signature of zigzag-edged G-SG fractals.

To examine the fine structure of the spectrum, Fig.~\ref{DOS}(b) is an enlarged view of the DOS in the range $1.0<E/t<2.5$, focusing on $I$=5, 6 and 7. It is evident that the DOS undergoes only minor changes for $I\geq5$, and the main spectral features are already converged at $I=6$. This suggests that the $I=6$ system is sufficiently large to capture the essential electronic properties of high-order G-SG fractals while remaining computationally efficient.

The zoomed DOS also reveals clear self-similar spectral features. Several peaks appear at nearly the same energies for different iteration orders, indicating that certain electronic states are associated with local sub-fractal units that are repeatedly embedded in larger structures. In this sense, the DOS of a higher-order G-SG can be viewed as an extension of the spectra of its lower-order building blocks. The persistence of these pinned peaks reflects the self-similar geometry of the lattice and anticipates the real-space quasi-eigenstate distributions discussed in the next subsection. In addition, some narrow gaps remain stable as the system size increases, suggesting that these spectral gaps are governed by the intrinsic geometry and connectivity of the G-SG fractal rather than by finite-size effects.

\begin{figure*}[tbp]
\centering
\includegraphics[width=1.0\textwidth]{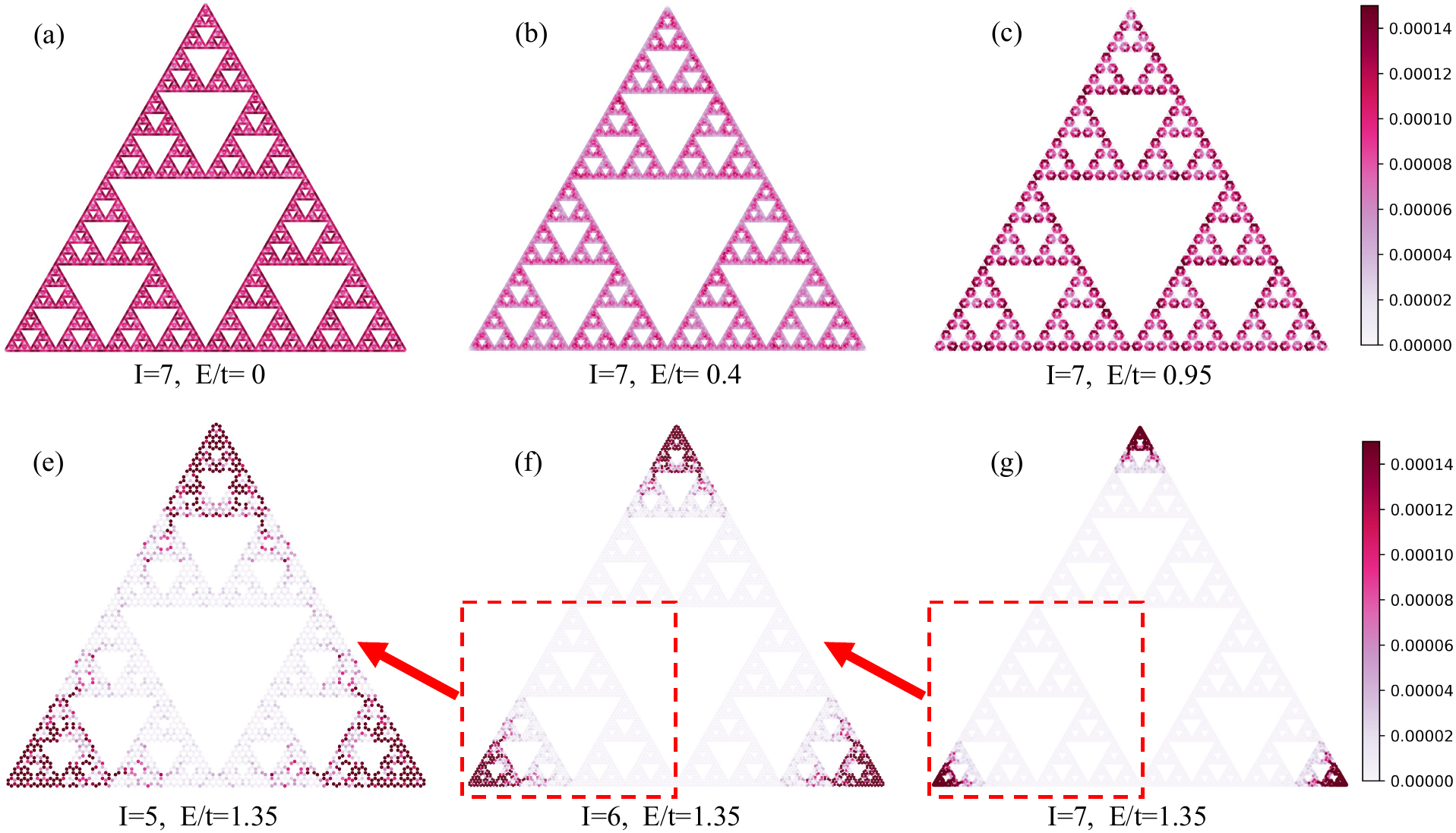}
\caption{(a-c) The real-space distribution of quasi-eigenstates for G-SG with the same iteration ($I=7$) at energies of $E/t=0$, $E/t=0.4$, $E/t=0.95$. (e-g) The real-space distribution of quasi-eigenstates for G-SG with different iterations ($I$=5 to 7) at a fixed energy ($E/t=1.35$).} 
\label{eigenstates}
\end{figure*}

\subsection{Distribution of eigenstates} \label{Qe}
To further clarify the origin of the spectral features discussed above, we calculate the quasi-eigenstates of G-SG fractals and examine their real-space probability-density distributions. Fig.~\ref{eigenstates}(a)-(c) show representative quasi-eigenstates for the $I=7$ structure at $E/t=0, 0.4$, and $0.95$, respectively. These results provide a direct connection between the DOS features and the spatial character of the corresponding electronic states.

We first focus on the zero-energy state ($E/t=0$) in Fig.~\ref{eigenstates}(a), corresponding to the prominent central peak in Fig.~\ref{DOS}(a). The probability density is distributed mainly along the zigzag edges, including both the outer boundary of the sample and the internal pore edges generated during the fractal iteration. This localization behavior is consistent with the edge states of zigzag graphene structures. In the present G-SG geometry, the iterative formation of triangular pores introduces a large number of internal zigzag boundaries, which substantially enhances the contribution of edge-localized states. Therefore, the accumulation of these edge-localized states at the Fermi level ($E/t=0$) explains the intensity and specificity of the central peak in the DOS spectrum.

Fig.~\ref{eigenstates}(b) shows the quasi-eigenstate distribution at $E/t=0.4$, which lies inside the energy gap identified in the DOS spectrum. Compared to Fig.~\ref{eigenstates}(a) and (c), the probability density is very weak over the whole lattice and does not form a localized pattern or an extended state. This is consistent with the nearly vanishing DOS in this energy window. The weak residual weight in the plotted quasi-eigenstate should be understood as a consequence of the finite energy resolution in the numerical calculation rather than as evidence of a well-defined eigenstate. The absence of spectral weight in this region reflects the suppression of electronic states by the connectivity constraints and boundary effects of the G-SG lattice.

At $E/t=0.95$, as shown in Fig.~\ref{eigenstates}(c), the probability density displays a markedly different behavior. Instead of spreading over the entire fractal, the state is mainly confined within local sub-fractal motifs of the $I=7$ structure. These motifs correspond to lower-order building blocks that are preserved during the self-similar growth of G-SG. Such localization indicates that some finite-energy states are governed primarily by local geometric units rather than by the full system size. This also explains why certain DOS peaks remain pinned at nearly the same energies as the iteration number increases.

\begin{figure*}[tbp]
\centering
\includegraphics[width=0.98\textwidth]{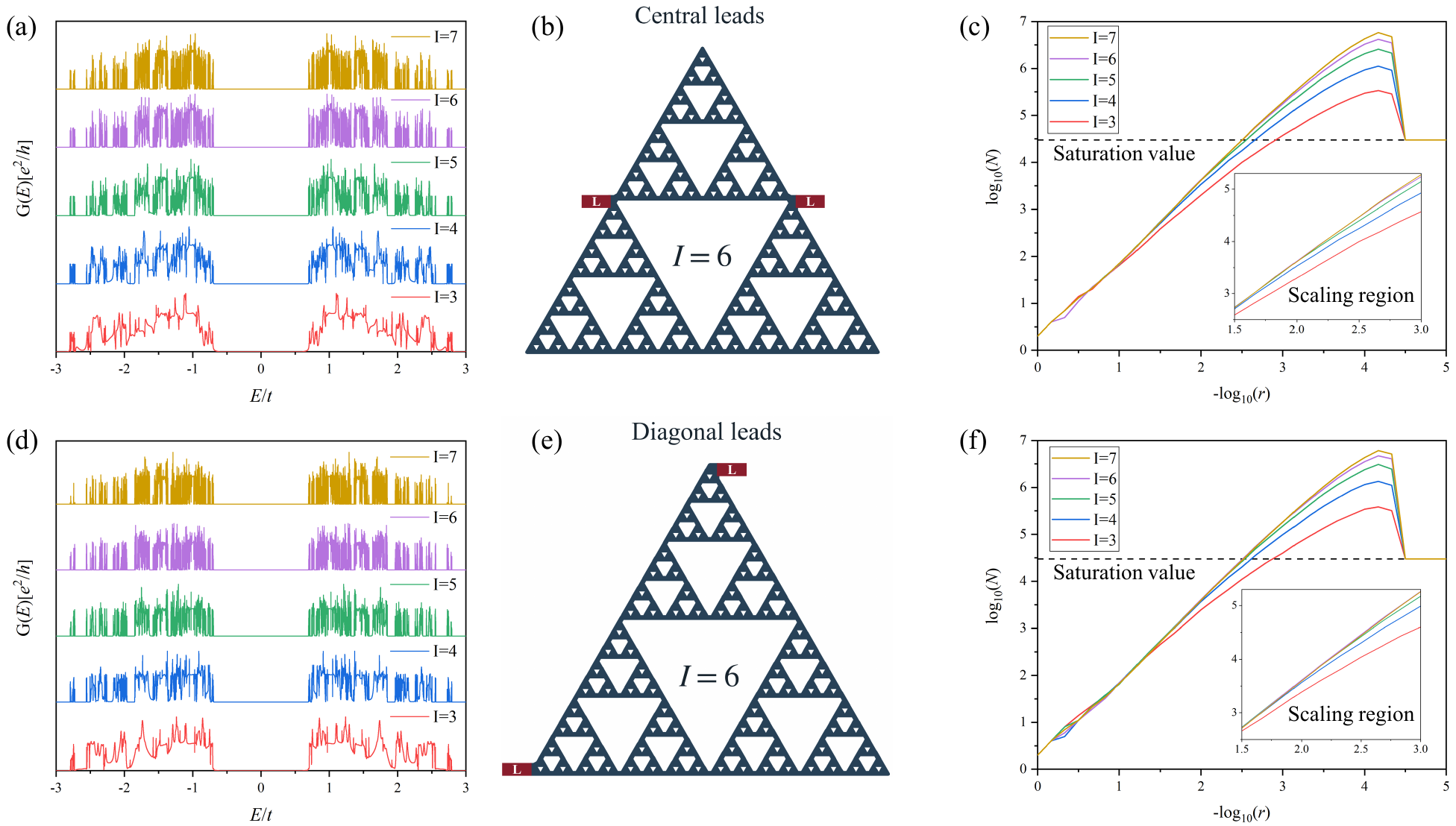}
\caption{(a, d) Conductance $G(E)$ in units of $e^{2}/h$ as a function of energy $E$ in G-SG with different iterations. The lead configurations are correspondingly at central leads (middle/middle) and diagonal leads (bottom/top) positions as sketched in (b, e). (c, f) Box-counting algorithm analysis of the conductance fluctuations for (a, d).} 
\label{Conductance_BC}
\end{figure*}

To further examine the self-similar nature of these electronic states, we select a peak in the DOS at $E/t=1.35$ and compare the quasi-eigenstate distributions at this same energy for different iteration orders, as shown in Figs.~\ref{eigenstates}(e)-(g). The spatial patterns for $I=5$, $6$ and $7$ exhibit a clear hierarchical correspondence: the localized density clusters observed in I=5 system (Fig.~\ref{eigenstates}(e)) map exactly to individual sub-fractal domains in I=6 system (Fig.~\ref{eigenstates}(f)), which further contract into structurally identical sub-units in $I=7$ system (Fig.~\ref{eigenstates}(g)). After increasing the iteration number, the main probability-density features are reproduced within smaller sub-fractal units of the larger structure. In other words, the wavefunction distribution at higher iteration orders retains the spatial character of the corresponding lower-order system.

This behavior provides a real-space interpretation of the self-similar features observed in the DOS. The peaks that persist across different iteration orders can be associated with electronic states localized in geometrically similar sub-fractal units. As the G-SG structure grows, these local motifs are replicated, allowing the corresponding states to reappear at similar energies. Therefore, the quasi-eigenstate distributions suggest that the self-similarity of the G-SG lattice is not only a geometric property, but is also reflected in the electronic wavefunctions.

Overall, Fig.~\ref{eigenstates} shows three representative types of electronic states in G-SG fractals: zero-energy states localized along zigzag boundaries, gap-region states with negligible spectral weight, and finite-energy states confined within lower-order sub-fractal motifs. These results establish the microscopic connection between the fractal geometry, the localization properties of electronic states, and the main DOS features discussed in the previous subsection. 

\subsection{Quantum transport}
In previous studies of graphene Sierpinski carpet (SC) systems (Ref.~\cite{yang2020confined,yang2022electronic,yang2024electronic}), quantum conductance fluctuations were shown to carry information about the underlying fractal geometry. In particular, the box-counting (BC) dimension extracted from conductance fluctuations is related to the Hausdorff dimension of the corresponding fractal lattice. However, for the conventional Sierpinski gasket constructed on a triangular lattice, the BC dimension of the conductance fluctuations was reported to converge to approximately 1.22 \cite{2016transport}, which differs significantly from its Hausdorff dimension $d_{\rm H}  \equiv \log_{{\cal L}}{\cal N}$ $\simeq 1.58$. This raises the natural question of whether the correlation can be improved when the SG geometry is implemented on a graphene honeycomb lattice. The resulting structure differs from the ideal triangular-lattice SG in its connectivity, boundary structure, and sublattice properties.

To address this issue, we calculate the two-terminal quantum conductance of G-SG using the Landauer formula within the Kwant package \cite{kloss2021tkwant,groth2014kwant}. The scattering region is described by the same nearest-neighbor tight-binding Hamiltonian used in the electronic-structure calculations. Since the numerical value of the conductance can be changed by the number, position, and width of the electrodes, we consider two representative lead configurations, as illustrated in Fig.~\ref{Conductance_BC}(b, e). In the first configuration, two leads are attached to the middle parts of the left and right edges, denoted as the central-lead configuration. In the second configuration, the leads are attached in a diagonal arrangement, with one lead connected to the lower part of the left edge and the other to the upper part of the right edge.

The calculated conductance spectra $G(E)$ are shown in Fig.~\ref{Conductance_BC}(a,d). For both lead configurations, a clear conductance gap appears around the center of the energy spectrum. Within this energy window, the conductance vanishes completely, indicating the absence of available transmission channels. The width of this transport gap is consistent with the energy gap observed in the DOS spectrum in Fig.~\ref{DOS}(a), suggesting that the insulating behavior mainly originates from the lack of electronic states in this energy range. This agreement between DOS and conductance also indicates that the gap is an intrinsic spectral feature of the G-SG structure rather than a consequence of a particular choice of lead contacts.

Outside the central gap, the conductance exhibits pronounced aperiodic fluctuations. These fluctuations arise from quantum interference in the self-similar and non-periodic lattice, where electron waves propagate through multiple paths formed by the hierarchical pore structure. As the iteration increases, the conductance spectra become increasingly complex, reflecting the growth of available scattering paths and the emergence of finer geometric features.

To quantify the fractal character of these conductance fluctuations, we apply the box-counting method to the calculated $G(E)$ curves. In this analysis, the conductance curve is covered by boxes of size $r$, and the number of occupied boxes $N(r)$ is counted. For a fractal-like curve, $N(r)$ follows a scaling relation $N(r) \propto r^{-d_{\rm BC}}$, so that $d_{\rm BC}$ can be extracted from the slope of $\log_{10}N(r)$ as a function of $-\log_{10}(r)$ in the scaling region. As shown in Fig.~\ref{Conductance_BC}(c, f), the large $r$ region is excluded because the box size is too large to resolve the conductance fluctuations, while the very small $r$ region is also excluded because the number of occupied boxes approaches a saturation value determined by the finite data resolution. The BC dimension is therefore obtained only from the intermediate scaling region.

The extracted $d_{\rm BC}$ values are summarized in Table.~\ref{BC_dimension}. For the central lead configuration, $d_{\rm BC}$ increases from 1.25587 at $I=3$ to 1.65670 at $I=7$. For the diagonal lead configuration, it increases from 1.23846 at $I=3$ to 1.66125 at $I=7$. In both cases, the growth of $d_{\rm BC}$ becomes slower at higher iteration orders, indicating that the BC dimension gradually approaches a converged value close to 1.66. This convergence is visually evident in Fig.~\ref{Conductance_BC}(c, f): the separation between curves within the scaling region narrows as $I$ increases, reflecting the diminishing impact of further iteration on $d_{\rm BC}$. Although this converged value of $d_{\rm BC}$ is not identical to the Hausdorff dimension of the ideal SG geometry ($d_{\rm H}\simeq 1.58$), the deviation is much smaller than that reported for the conventional triangular-lattice SG model, where $d_{\rm BC}$ converges to about 1.22 \cite{2016transport}. This comparison indicates that conductance fluctuations in graphene-based SG fractals retain a clearer geometric signature.
The similar convergence behavior obtained from the two different lead configurations suggests that the extracted dimension mainly reflects the intrinsic fractal geometry of G-SG rather than being dominated by contact details.

\begin{table}[H]
\caption{The numerical results of BC algorithm for G-SG with different iterations. Two cases where central leads and diagonal leads configurations are shown.}
\label{BC_dimension}
\begin{tabular*}{\linewidth}{c@{\extracolsep{\fill}}c c c}
\hline\hline
\multicolumn{2}{c}{Central leads} & \multicolumn{2}{c}{Diagonal leads} \\
$I$ & $d_{\rm H}$ & $I$ & $d_{\rm H}$ \\
\hline
$3$ & 1.25587 & $3$ & 1.23846 \\
$4$ & 1.40894 & $4$ & 1.43682 \\
$5$ & 1.53646 & $5$ & 1.56869 \\
$6$ & 1.61622 & $6$ & 1.63883 \\
$7$ & 1.65670 & $7$ & 1.66125 \\
\hline\hline
\end{tabular*}
\end{table}

\subsection{Plasmon}
We use Eqs.~\eqref{eq:plasmon_dielectric}-\eqref{eq:plasmon_eels} to calculate the plasmonic response of G-SG with nearest-neighbor hopping $t=2.8\,\mathrm{eV}$ and lattice constant $a=2.46\,\mathrm{\AA}$. We set $\mu=0.4\,\mathrm{eV}$, $T=300\,\mathrm{K}$, and $\Gamma=6\,\mathrm{meV}$. For $I=6$ and $7$, we diagonalize the tight-binding Hamiltonian in the even and odd sectors of reflection about the vertical symmetry axis and include both sectors in the response. To evaluate $L(q_x,\omega)$, we linearly deposit the transition weights on a transition-energy grid with spacing $\Gamma/8$. The spectra in Fig.~\ref{fig:plasmon_eels} use 81 common momentum points over $0\leq q_x\leq\pi/a$ and a probe-energy step of $\Delta(\hbar\omega/t)=0.0015$.

\begin{figure}[H]
\centering
\includegraphics[width=9.0cm]{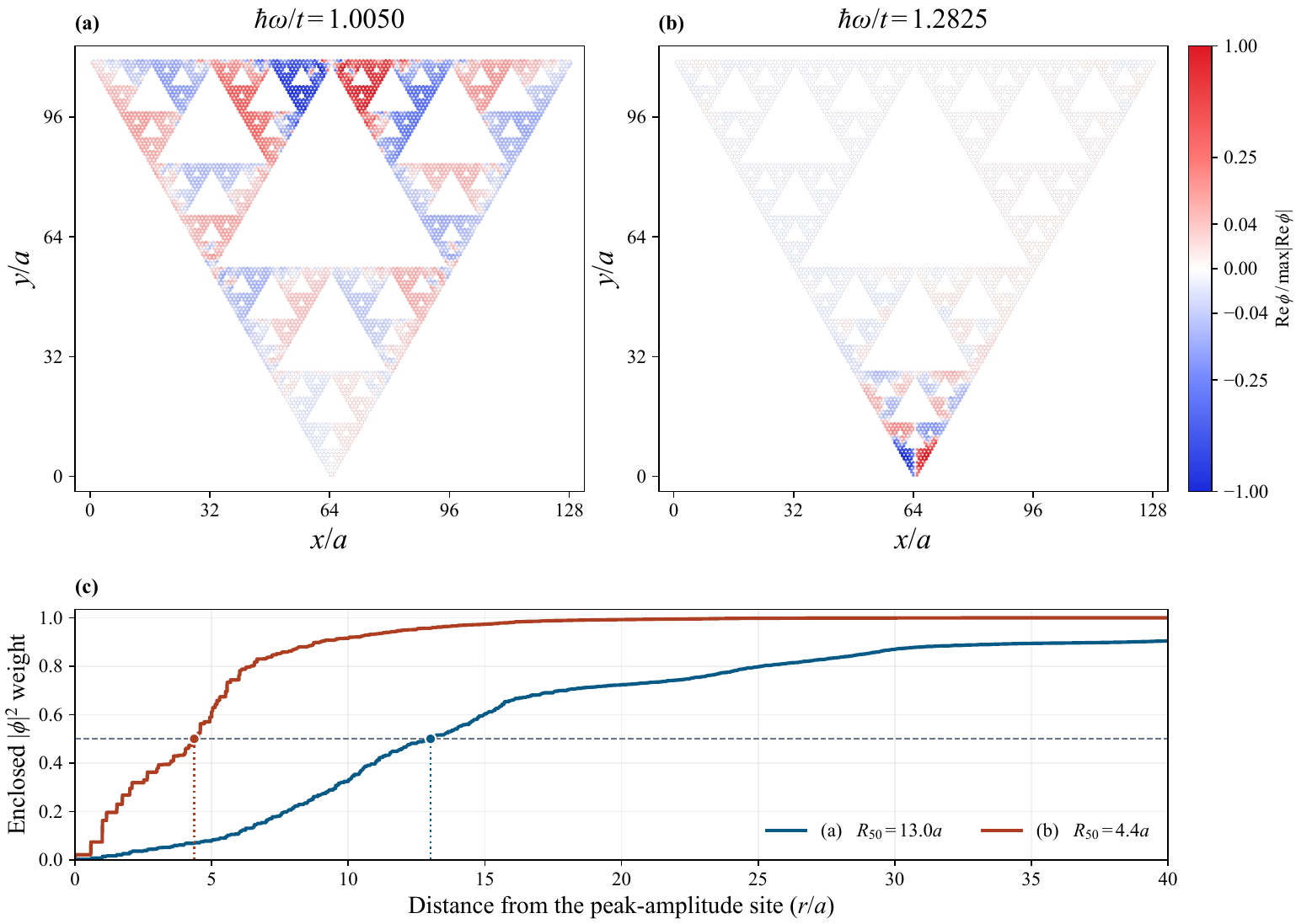}
    \caption{Real-space profiles of two dielectric eigenmodes in the $I=6$ G-SG. Panels (a) and (b) show the real part of the mode with the largest $-\operatorname{Im}[1/\epsilon_n(\omega)]$ at $\hbar\omega/t=1.0050$ and $1.2825$, respectively. Each map is scaled by the maximum absolute value of its real part. Red and blue indicate positive and negative amplitudes. (c) Cumulative fraction of the mode weight, obtained by summing $|\phi_i|^2$ within radius $r$ of the maximum-amplitude site of each mode. The dashed horizontal line marks half of the total weight, and the vertical guides mark the corresponding $R_{50}$. Here $a=2.46\,\mathrm{\AA}$ and $t=2.8\,\mathrm{eV}$.}
    \label{fig:plasmon_modes}
\end{figure}

\begin{figure}[H]
\centering
\includegraphics[width=9.0cm]{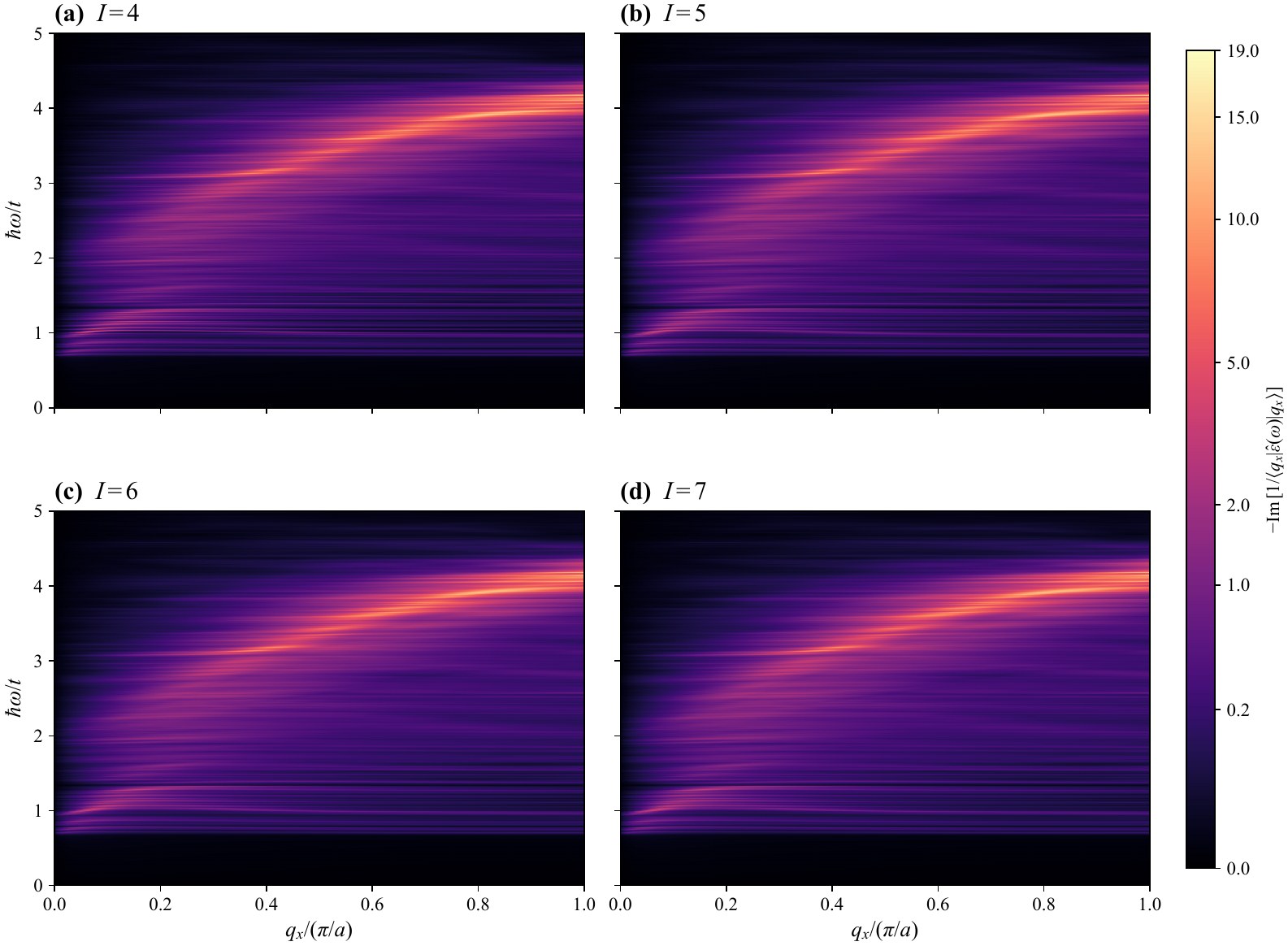}
    \caption{Momentum-resolved loss $-\operatorname{Im}[1/\langle q_x| \hat{\epsilon}(\omega)|q_x\rangle]$ for G-SG at (a) $I=4$, (b) $I=5$, (c) $I=6$, and (d) $I=7$. The momentum transfer is along the $x$ axis. The horizontal and vertical axes show $q_x/(\pi/a)$ and $\hbar\omega/t$, respectively. All panels use the same nonlinear color scale, with $a=2.46\,\mathrm{\AA}$ and $t=2.8\,\mathrm{eV}$.}
    \label{fig:plasmon_eels}
\end{figure}

We select the frequencies for the real-space maps in Fig.~\ref{fig:plasmon_modes} from the projected loss in Eq.~\eqref{eq:plasmon_eels} on the finer $I=6$ momentum grid. At fixed $q_xa/\pi=0.05625$ and $0.15$, the selected local maxima along the frequency axis occur at $\hbar\omega/t=1.0050$ and $1.2825$, respectively. We then solve Eq.~\eqref{eq:plasmon_eigenmode} at each selected frequency and retain the right eigenmode with the largest modal loss, denoting its index by $n_1(\omega)$. We normalize the site amplitudes $\phi_i=\langle\mathbf{r}_i|\phi_{n_1(\omega)}(\omega)\rangle$ so that $\sum_i|\phi_i|^2=1$ and choose the overall phase to make the largest-magnitude component real and positive. The maps show
$\operatorname{Re}\phi_i/\max_j|\operatorname{Re}\phi_j|$. To compare spatial confinement, we sum $|\phi_i|^2$ over the sites within a radius $r$ of the largest-amplitude site and define $R_{50}$ as the smallest radius enclosing at least half of the total weight.

The real part of the mode in Fig.~\ref{fig:plasmon_modes}(a) has its largest amplitudes near the upper edge and alternates in sign across several subgaskets. In Fig.~\ref{fig:plasmon_modes}(b), the mode is concentrated near the lower tip. The cumulative weights in Fig.~\ref{fig:plasmon_modes}(c) give $R_{50}=13.0a$ and $4.4a$, respectively, with the latter corresponding to about $1.1\,\mathrm{nm}$. For these unit-normalized eigenvectors, the inverse participation ratio $\mathrm{IPR}=\sum_i|\phi_i|^4$ is $1.20\times10^{-3}$ and $1.08\times10^{-2}$, respectively. The smaller \(R_{50}\) and nearly ninefold larger IPR show that the mode in Fig.~\ref{fig:plasmon_modes}(b) is more strongly confined than the mode in Fig.~\ref{fig:plasmon_modes}(a).
Notably, the tip-confined mode on the graphene honeycomb lattice qualitatively resembles the localized mode reported for a triangular-lattice gasket, while the representative modes of the square-lattice carpet extend across several regions of the sample [Figs.~3(a), (b), and (d) of Ref.~\cite{westerhout2018plasmon}]. The finite ramification of the gasket may contribute to the observed tip confinement by limiting connectivity between its subgaskets.

Fig.~\ref{fig:plasmon_eels} shows the momentum-resolved loss for $I=4$--$7$. In all four spectra, the dominant high-energy loss ridge generally shifts to higher energies as $q_x$ increases. The position of this ridge changes little between $I=6$ and $I=7$. In both spectra, the dominant peaks at $q_xa/\pi=0.4$, $0.6$, and $1.0$ occur at $\hbar\omega/t\simeq 3.18$, $3.61$, and $4.17$, respectively. A separate feature near $\hbar\omega/t=0.72$ is weakly dispersive. For $I=6$ and $I=7$, its local peak remains within $0.7185\leq\hbar\omega/t\leq0.7245$ over $0.2\leq q_xa/\pi\leq0.9$. This feature lies below both frequencies selected for the real-space maps in Fig.~\ref{fig:plasmon_modes}. Together, the loss spectra and real-space maps show that strong confinement of selected plasmon modes coexists with a pronounced dispersive loss ridge in G-SG.

\section{SUMMARY}\label{sec:Summary}
We have investigated the electronic structure, quantum transport, and plasmonic response of zigzag-edged graphene Sierpinski gasket (G-SG) fractals within a tight-binding framework. The calculated density of states shows a clear evolution from discrete delta-like peaks to a quasi-continuous spectrum as the system size increases. Two symmetric energy gaps appear on both sides of the zero-energy peak, while the pronounced central peak at $E/t=0$ originates from zigzag edge states localized at both the outer boundary and the internal pore edges of the fractal structure. At higher iteration orders, DOS peaks persist at nearly unchanged energies, revealing spectral self-similarity. Narrow gaps in the spectrum also remain stable as the system grows, suggesting that the geometry and connectivity of the G-SG contribute to their formation.

The real-space quasi-eigenstate distributions further clarify the microscopic origin of these spectral features. Zero-energy states are mainly confined along zigzag boundaries, whereas states in the gap region carry negligible spectral weight. At selected finite energies, the wavefunctions are localized within lower-order sub-fractal motifs and are reproduced in a scale-invariant manner as the iteration order increases. These results demonstrate that the self-similar geometry of G-SG is directly reflected not only in the DOS but also in the spatial structure of the electronic wavefunctions.

Quantum transport calculations reveal a central conductance gap whose width is consistent with the gap observed in the DOS, indicating that the insulating behavior mainly arises from the absence of available electronic states in this energy range. Outside the gap, the conductance exhibits strong aperiodic fluctuations caused by quantum interference in the hierarchical lattice. Applying box-counting analysis to these fluctuations, we find that the extracted dimension $d_{\rm BC}$ gradually converges to approximately 1.66 for high iteration orders. Although this value does not exactly coincide with the Hausdorff dimension of the ideal SG geometry, the discrepancy is much smaller than that found in the conventional triangular-lattice SG model. This suggests that conductance fluctuations in graphene-based SG fractals retain a clear geometric signature and can serve as an experimentally accessible probe of the underlying fractal structure.

In addition, selected plasmon modes in G-SG exhibit strong real-space confinement. In particular, the tip-confined mode has a spatial profile distinct from the more extended examples reported for a square-lattice Sierpinski carpet. The finite ramification of the gasket may contribute to this confinement by limiting connectivity between its subgaskets. Taken together, these results show how the self-similar geometry and zigzag-edge configuration of G-SG jointly shape its electronic, transport, and plasmonic properties. This work provides useful insight for understanding graphene-based fractal nanostructures and may offer guidance for future electronic and optical modulation devices based on fractal graphene architectures.

\begin{acknowledgements}
This work was supported by the National Natural Science Foundation of China (Grants No. 12425407, T2495255, and 12547165). X. Yang acknowledges the support from China Postdoctoral Science Foundation (Grant No. 2024M762461). Q. Yao acknowledges the support from National Natural Science Foundation of China (Grant No. 12404272) and Guangdong Basic and Applied Basic Research Foundation (Grant No. 2026A1515011917). W.Z. gratefully acknowledges support from the Hubei Provincial Young Science and Technology Talent “Morning Light” Support Program and the Hongyi Postdoctoral Fellowship at Wuhan University.
\end{acknowledgements}

\bibliographystyle{apsrev4-2}
\bibliography{ref}
\end{document}